\documentclass[aps,nofootinbib,preprint,superscriptaddress]{revtex4}%
\usepackage{hyperref}
\usepackage{amsmath}
\usepackage{amsfonts}
\usepackage{amssymb}
\usepackage{graphicx}
\usepackage{color}%
\providecommand{\U}[1]{\protect\rule{.1in}{.1in}}

\begin{document}
\title{Calculating Stringy Scaling Violations by Higher derivative $K$-identities and
$K$ Recurrence relations}
\author{Sheng-Hong Lai}
\email{shlai@cycu.edu.tw}
\affiliation{Department of Physics and Center for High Energy Physics, Chung Yuan Christian
University, Chung Li City, Taiwan, R.O.C.}
\author{Jen-Chi Lee}
\email{jcclee@cc.nctu.edu.tw}
\affiliation{Department of Electrophysics and Center for Theoretical and Computational
Physics (CTCP), National Yang Ming Chiao Tung University, Hsinchu, Taiwan, R.O.C.}
\author{Yi Yang}
\email{yangyi3@shanghaitech.edu.cn}
\affiliation{Center for Fundamental Physics (CFP), School of Physical Science and
Technology, ShanghaiTech University, Shanghai, P.R.C.}
\date{\today}

\begin{abstract}
We propose an infinite set of higher derivative $K$ identities $(HDKI)$ and
$K$ recurrence relations valid for all energies to systematically calculate
the stringy scaling violations or arbitrary higher order corrections of hard
string scattering amplitudes ($HSSA$).

\end{abstract}
\maketitle

\section{Introduction}

Recently, there are interesting developments of the calculation of hard string
scattering amplitudes ($HSSA$) \cite{Rep,Lau}. In particular, the well known
infinite linear relations \cite{Gross} among $4$-point leading order $HSSA$
\cite{ChanLee,ChanLee2,CHLTY2,CHLTY1} of $26D$ open bosonic string theory were
extended to higher $n$-point $HSSA$, and the concept of the \textit{stringy
scaling} \cite{hard, Regge,Komaba} was proposed by the present authors.
Stringy scaling implies that the degree of freedom or number of kinematic
variables reduces for the leading order $n$-point $HSSA$.

Moreover, the leading order calculation of $HSSA$ has been generalized to
higher order ones and the stringy scaling loop expansion ($SSLE$) \cite{loop}
was introduced to calculate higher order corrections of $HSSA$. This $SSLE$ is
a powerful approximation scheme as it contains only finite number of vacuum
diagram terms at each loop order due to a vacuum diagram constraint and a
topological graph constraint \cite{loop}.

In the saddle point calculation of string tree-level $HSSA$ in the $SSLE$, the
saddle point equation ($SPE$) can be exactly solved only for the case of
$4$-point $HSSA$ calculation at hard scattering limit ($HSL$), and is in
general difficult to solve for higher $n$-point ($n\geq5$) or higher order
$HSSA$ calculation. So instead of solving $SPE$, the authors in
\cite{hard,Komaba,two} made use of the so-called $K$-identities without
solving the $SPE$ to simplify the $HSSA$ calculation. The original
$K$-identities were valid only at $HSL$, and were discovered by identifying
two different calculation of constant ratios among $HSSA$ at each fixed mass
level, namely, the saddle point calculation and the calculation of decoupling
of zero norm states.

In this letter, we propose a program to extend the previous $HSSA$ calculation
to arbitrary energies and simplify the calculation of higher order $HSSA$ in
the $SSLE$. We will derive an infinite set of higher derivative $K$ identities
($HDKI$) and $K$ recurrence relations which are both valid for all energies.
In particular in the $HSL$ and at the saddle point, the lowest order $HDKI$
reproduces the original $K$-identities in \cite{hard,Komaba,two}.

The $HDKI$ together with the $K$ recurrence relations can be used to
systematically calculate stringy scaling violations or arbitrary higher order
corrections of $HSSA$ calculated previously. For simplicity, we will use $3$
examples of $4$-point $HSSA$ to illustrate the calculation and calculate up to
the next to leading order $HSSA$.

\section{$K$-identities from string theory}

In this section, we begin with the review of the lowest order $K$-identities
derived from string theory at $HSL$ and, on the other hand, provide an
independent proof of it without using string theory. We first derive the
$K$-identities from the calculation of $HSSA$ in string theory \cite{hard}. In
the calculation of $n$-point $HSSA$ with $r$ transverse directions, the
general high energy states at each fixed mass level $M^{2}=2(N-1)$ can be
written as\bigskip\ \cite{hard}%
\begin{equation}
\left\vert \left\{  p_{i}\right\}  ,2m,2q\right\rangle =\left(  \alpha
_{-1}^{T_{1}}\right)  ^{N+p_{1}}\left(  \alpha_{-1}^{T_{2}}\right)  ^{p_{2}%
}\cdots\left(  \alpha_{-1}^{T_{r}}\right)  ^{p_{r}}\left(  \alpha_{-1}%
^{L}\right)  ^{2m}\left(  \alpha_{-2}^{L}\right)  ^{q}\left\vert
0;k\right\rangle , \label{HES}%
\end{equation}
where $\sum_{i=1}^{r}p_{i}=-2(m+q)$ with\ $r\leq24$, and $p_{j}$, $m$ and $q$
are nonnegative integers.\ In Eq.(\ref{HES}), we have Defined $e^{P}=\frac
{1}{M_{2}}(E_{2},\mathrm{k}_{2},\vec{0})=\frac{k_{2}}{M_{2}}$ the momentum
polarization, $e^{L}=\frac{1}{M_{2}}(\mathrm{k}_{2},E_{2},\vec{0})$ the
longitudinal polarization and the transverse polarization $e^{\hat{T}%
}=(0,0,\vec{\omega})$.\bigskip\ In the calculation of leading order $HSSA$,
one identifies $e^{P}=e^{L}$. \cite{ChanLee,ChanLee2} However, in the next to
leading order $HSSA$ calculation $e^{P}\neq e^{L}$. Note that we have
generalized the transverse polarization $e^{T}=(0,0,1)$ on the scattering
plane in the $4$-point $HSSA$ calculation to $e^{\hat{T}}=(0,0,\vec{\omega})$
where%
\begin{equation}
\omega_{i}=\cos\theta_{i}\prod\limits_{\sigma=1}^{i-1}\sin\theta_{\sigma
}\text{, }i=1,\cdots,r,\text{ }\theta_{r}=0, \label{228}%
\end{equation}
are the solid angles in the transverse space spanned by $24$ transverse
directions $e^{T_{i}}$. The ratios among $n$-point $HSSA$ for different string
states $v_{2}$ at each fixed mass level can then be calculated by the method
of decoupling of $ZNS$ to be \cite{hard}%
\begin{equation}
\frac{\mathcal{T}^{\left(  \left\{  p_{i}\right\}  ,2m,2q\right)  }%
}{\mathcal{T}^{\left(  \left\{  0_{i}\right\}  ,0,0\right)  }}=\frac{\left(
2m\right)  !}{m!}\left(  \frac{-1}{2M_{2}}\right)  ^{2m+q}\prod_{i=1}%
^{r}\omega_{i}^{p_{i}}, \label{100}%
\end{equation}
where $\mathcal{T}^{\left(  \left\{  0_{i}\right\}  ,0,0\right)  }$ is the
$HSSA$ with $\nu_{2}$ to be the leading Regge trajectory state at mass level
$M^{2}=2(N-1)$.\ Note that we have fixed vertices $v_{1}$, $v_{3}$, $\cdots
$,$v_{n}$ in the $n$-point $HSSA$ $\mathcal{T}^{\left(  \left\{
p_{i}\right\}  ,2m,2q\right)  }$ in Eq.(\ref{100}) and have omitted their
indices. It is important to note that Eq.(\ref{100}) implies that the number
of kinematic variables reduces and the degree of stringy scaling is
\cite{hard}%
\begin{equation}
\text{dim}\mathcal{M}_{1}=\frac{\left(  r+1\right)  \left(  2n-r-6\right)
}{2}.
\end{equation}

On the other hand, the ratios in Eq.(\ref{100}) with $(n-1)$ tachyons $v_{1}$,
$v_{3}$, $\cdots$,$v_{n}$ can be calculated by using saddle point method. In
the calculation of $n$-point $HSSA$ of open bosonic string theory, we define%
\begin{equation}
f=-\sum_{i>j}\frac{k_{i}\cdot k_{j}}{\Lambda}\ln\left(  x_{i}-x_{j}\right)
\text{, \ }\Lambda=-k_{1}\cdot k_{2},i,j=1,2,\cdots,n, \label{f}%
\end{equation}
where $k_{i}$ and $x_{i}$ are the momentum and worldsheet position of the
$i$-th vertex. The coordinate-dependent $K_{j}$ vectors are defined to be
\cite{hard}%
\begin{equation}
K_{j}(x_{1},x_{2},\cdots,x_{n})=-\sum_{i\neq j}\frac{k_{i}}{x_{i}-x_{j}%
}\text{, }j=1,\cdots,n. \label{kj}%
\end{equation}
In the saddle point calculation of $HSSA$, the saddle point $(x_{1}%
,x_{2},x_{3},\cdots,x_{n})$ is defined to be the solution of the system of
$SPE$%
\begin{equation}
\frac{\partial}{\partial x_{j}}f(x_{1},x_{2},x_{3},\cdots,x_{n})=0,\text{
}j=1,2,\cdots,n, \label{spe}%
\end{equation}
which can also be written as
\begin{equation}
\mathcal{E}_{k}=k_{k}\cdot K_{k}=-\sum_{i\neq k}^{n}\frac{k_{ik}}{x_{i}-x_{k}%
}=0,\qquad k=1,\ldots,n. \label{spt}%
\end{equation}
The $SPE$ in the form of Eq.(\ref{spt}) is also known as the scattering
equation in the $CHY$ formalism, which corresponds to the $SPE$ in the $HSL$
in string theory. The $SPE$ are in general difficult to solve for higher $n$.
For some cases, one can use the $SL(2,R)$ symmetry to fix $3$ points of
$x_{j}$.

The ratios in Eq.(\ref{100}) can then be calculated by the saddle point method
to be \cite{hard} ($K_{2}^{T_{j}}=K_{2}\cdot e^{T_{j}}$)%

\begin{equation}
\frac{\mathcal{T}^{\left(  \left\{  p_{i}\right\}  ,2m,2q\right)  }%
}{\mathcal{T}^{\left(  \left\{  0_{i}\right\}  ,0,0\right)  }}=\frac{\left(
2m\right)  !}{m!}\left(  \frac{-1}{2M_{2}}\right)  ^{2m+q}\prod\limits_{j=1}%
^{r}\left(  \frac{\tilde{K}_{2}^{T_{j}}}{\sqrt{2\Lambda\tilde{f}_{22}}%
}\right)  ^{p_{j}} \label{zn}%
\end{equation}
where $\tilde{K}_{2}$ means $K_{2}$ evaluated at the saddle-point etc. and
$f_{22}=\frac{\partial^{2}f}{\partial x_{2}^{2}}$ with $f$ \ defined in
Eq.(\ref{f}). Finally, the identification of Eq.(\ref{100}) and Eq.(\ref{zn})
leads to the $K$-identities ($j=2$)%
\begin{equation}
\tilde{K}_{j}\cdot\tilde{K}_{j}+2k_{j}\cdot\partial_{j}\tilde{K}_{j}=0.
\label{KII}%
\end{equation}

It is interesting to find that the $K$-identities in Eq.(\ref{KII}) can be
explicitly proved independently without using string theory. Indeed, in the
$HSL$, $k_{ij}$\ ($i\neq j$) goes to infinity and $k_{j}^{2}$ is finite and
can be ignored, one can calculate
\begin{equation}
I_{k}:=K_{k}\cdot K_{k}+2k_{k}\cdot\partial_{k}K_{k}.=\sum_{i\neq k,j\neq
k,i>j}^{n}\frac{2k_{ij}}{\left(  x_{i}-x_{k}\right)  \left(  x_{j}%
-x_{k}\right)  }-\sum_{i\neq k}^{n}\frac{2k_{ik}}{\left(  x_{i}-x_{k}\right)
^{2}}. \label{bb}%
\end{equation}
After some manipulation, Eq.(\ref{bb}) can be reduced to
\begin{equation}
I_{k}=\sum_{i,j\neq k,i\neq j}^{n}\frac{2k_{ij}}{\left(  x_{k}-x_{i}\right)
\left(  x_{i}-x_{j}\right)  }-\sum_{i\neq k}^{n}\frac{2k_{ik}}{\left(
x_{i}-x_{k}\right)  ^{2}}. \label{cc}%
\end{equation}
One can then factor out a common factor and Eq.(\ref{cc}) can be rewritten as
\begin{equation}
I_{k}=\sum_{i\neq k}^{n}\frac{2}{x_{k}-x_{i}}\left[  \sum_{j\neq i,j\neq
k}^{n}\frac{k_{ij}}{x_{i}-x_{j}}+\frac{k_{ik}}{x_{i}-x_{k}}\right]  ,
\end{equation}
which gives%
\begin{equation}
I_{k}=\sum_{i\neq k}^{n}\frac{2}{x_{k}-x_{i}}\left[  \sum_{j\neq i}^{n}%
\frac{k_{ij}}{x_{i}-x_{j}}\right]  =\sum_{i\neq k}^{n}\frac{2}{x_{k}-x_{i}%
}\mathcal{E}_{i}%
\end{equation}
where $\mathcal{E}_{i}$ is given in the $SE$ in Eq.(\ref{spt}). Thus the whole
calculation reduces to the linear relation
\begin{equation}
I_{k}=\sum_{i\neq k}^{n}\frac{2}{x_{k}-x_{i}}\mathcal{E}_{i}. \label{equ}%
\end{equation}
in the $HSL$ even when $x_{k}$ is out of the saddle point! Since
$\mathcal{E}_{k}$ vanishes at the saddle point, Eq.(\ref{KII}) follows.

\section{The Higher derivative K-identities}

It is important to note that the identities proved in Eq.(\ref{equ}) is valid
even when $x_{k}$ is out of the saddle point. Indeed, it is also valid if we
replace the real variable $x_{k}$ by a complex variable $z_{k}$ and thus
extends the M\"{o}bius symmetry to $SL(2,C)$. This motivates us to define the
following "off-shell" $\mathcal{K}(z)$ function%
\begin{equation}
\mathcal{K}(z,z_{1},\cdots,z_{n})=\mathcal{K}(z)=\sum_{i=1}^{n}\frac{k_{i}%
}{z-z_{i}}=\frac{k_{j}}{z-z_{j}}+\mathcal{K}_{j}(z), \label{K}%
\end{equation}
where $\mathcal{K}_{j}(z)$\ is the regular part at $z=z_{j}$. In view of the
$K_{j}\cdot K_{j}$ term in the $K$-identities in Eq.(\ref{KII}), let's
calculate%
\begin{equation}
\mathcal{K}(z)^{2}-\left(  \frac{k_{i}}{z-z_{i}}\right)  ^{2}=\mathcal{K}%
_{j}(z)^{2}+2\frac{k_{i}}{z-z_{i}}\cdot\mathcal{K}_{j}(z). \label{K22}%
\end{equation}

To calculate the higher order stringy scaling violation terms in the expansion
of $HSSA$ calculation, we start from the exact formula in Eq.(\ref{K22})
without taking $HSL$, and do Laurent expansion for the two sides of the
equation. After some algebra, we obtain the $HDKI$
\begin{equation}
\frac{2}{(m+1)!}k_{i}\cdot\partial_{i}^{m+1}K_{i}+\frac{1}{m!}\partial_{i}%
^{m}(K_{i}\cdot K_{i})=-\sum_{j\neq i}\frac{2\mathcal{E}_{j}}{(z_{j}%
-z_{i})^{m+1}}+(m+1)\sum_{j\neq i}\frac{k_{j}^{2}}{(z_{j}-z_{i})^{m+2}}\text{,
\ }m\geq0\text{,} \label{HDm}%
\end{equation}
which is one of the main result of this letter. We list the cases of $m=0,1,2$
which will be used in the next section%
\begin{equation}
K_{i}\cdot K_{i}+2k_{i}\cdot\partial_{i}K_{i}=-\sum_{j\neq i}\frac
{2\mathcal{E}_{j}}{z_{j}-z_{i}}+\sum_{j\neq i}\frac{k_{j}^{2}}{(z_{j}%
-z_{i})^{2}}, \label{HD1}%
\end{equation}%
\begin{equation}
2K_{i}\cdot\partial_{i}K_{i}+k_{i}\cdot\partial_{i}^{2}K_{i}=-\sum_{j\neq
i}\frac{2\mathcal{E}_{j}}{(z_{j}-z_{i})^{2}}+2\sum_{j\neq i}\frac{k_{j}^{2}%
}{(z_{j}-z_{i})^{3}}, \label{HD2}%
\end{equation}%
\begin{equation}
(\partial_{i}K_{i})^{2}+K_{i}\cdot\partial_{i}^{2}K_{i}+\frac{1}{3}k_{i}%
\cdot\partial_{i}^{3}K_{i}=-\sum_{j\neq i}\frac{2\mathcal{E}_{j}}{(z_{j}%
-z_{i})^{3}}+3\sum_{j\neq i}\frac{k_{j}^{2}}{(z_{j}-z_{i})^{4}}. \label{HD3}%
\end{equation}
All the above identities are exact and are valid for all energies. In
particular, in the $HSL$ and at the saddle point, the simplest $HDKI$ in
Eq.(\ref{HD1}) reduces to the $K$-identities in Eq.(\ref{KII}).

\section{Stringy scaling violations from $HDKI$ and Recurrence relations}

In this section, we are going to use $HDKI$ and recurrence relations to
calculate and simplify the stringy scaling violation terms which are higher
order corrections of the $HSSA$. For illustration and simplicity, we will
calculate three next to leading order $4$-point $HSSA$. The $4$-point bosonic
open string tree level amplitude can be expanded around the saddle point for
large $\Lambda$ ($t-u$ channel)%

\begin{align}
\mathcal{T}(\Lambda) &  =\int_{1}^{\infty}dx\text{ }u\left(  x\right)
e^{-\Lambda f\left(  x\right)  }\nonumber\\
&  =\int_{1}^{\infty}dx\left(  \sum_{p\geq0}\frac{u_{0}^{\left(  p\right)  }%
}{p!}\left(  x-x_{0}\right)  ^{p}\right)  e^{-\Lambda f_{0}-\frac{1}{2}\Lambda
f_{0}^{\prime\prime}\left(  x-x_{0}\right)  ^{2}-\Lambda\sum_{j=3}\frac
{f_{0}^{\left(  j\right)  }}{j!}\left(  x-x_{0}\right)  ^{j}}\label{tt}%
\end{align}
where we have done $SL(2,R)$ fixing and $x_{0}=\tilde{x}$ is the saddle point,
solution of the $SPE$ in Eq.(\ref{spe}). To calculate higher order corrections
of $HSSA$, it is crucial to keep the higher derivative terms $f_{0}^{\left(
j\right)  }=f^{(j)}(x_{0})$ with $j\geq3$. For the case of $4$-point $HSSA$ on
the scattering plane with $r=1$ in Eq.(\ref{HES}),%
\begin{equation}
u(x)\equiv\left[  \frac{k_{1}\cdot k_{2}}{M}\right]  ^{2m+q}(1-x)^{-N+2m+2q}%
(f^{\prime})^{2m}(f^{\prime\prime})^{q}(-e^{T}\cdot k_{3})^{N-2m-2q}%
.\label{ff}%
\end{equation}
We will calculate $3$ one tensor three tachyons $HSSA$. The $3$ tensor states
at mass level $M_{2}^{2}=2(N-1)=4$ are
\begin{align}
|N,2m,2q\rangle &  =|3,0,0\rangle=(\alpha_{-1}^{T})^{3}|0;k_{2}\rangle
,\label{st1}\\
\text{ }|3,2,0\rangle &  =\alpha_{-1}^{T}(\alpha_{-1}^{L})^{2}|0;k_{2}%
\rangle,\label{st2}\\
|3,0,2\rangle &  =\alpha_{-1}^{T}\alpha_{-2}^{L}|0;k_{2}\rangle.\label{st3}%
\end{align}

We are going to introduce the $(T_{r},L_{r},P_{r})$ basis to do the
calculation. For the $4$-point case, after $SL(2,R)$ fixing,%
\begin{equation}
\mathcal{K}_{2}(z)=\frac{k_{1}}{z}+\frac{k_{3}}{z-1}, \label{pole}%
\end{equation}
and introduce the projections
\begin{equation}
X_{r}=e^{X}\cdot\partial_{r}\mathcal{K}_{2}=\partial_{r}\mathcal{K}_{2}^{X},
\end{equation}
where the polarizations are $X=\left(  T,L,P\right)  $ and $\mathcal{K}%
_{2}^{X}=e^{X}\cdot\mathcal{K}_{2}$.

After Gaussian integration, we obtain the saddle contribution%
\begin{equation}
\mathcal{T}(\Lambda)\sim e^{-\Lambda f(\tilde{x})}\sqrt{\frac{2\pi}%
{-M_{2}P_{1}}}\left[  Q^{(0)}+Q^{(1)}+Q^{(2)}+\cdots+Q^{(M)}+\cdots\right]  .
\label{qq}%
\end{equation}
It is important to note that for a given stringy scaling loop \cite{loop}
order $\frac{1}{\Lambda^{M}}$ in Eq.(\ref{qq}), there are only finite number
of terms due to a vacuum diagram constraint and a topological graph constraint
\cite{loop}. The $4$-point $HSSA$ corresponds to state in Eq.(\ref{st3}) with
$3$ tachyons calculated up to the next to leading order is
\begin{align}
Q_{302}  &  =Q_{302}^{(0)}+Q_{302}^{(1)},\nonumber\\
Q_{302}^{(0)}  &  =T_{0}L_{1},\nonumber\\
Q_{302}^{(1)}  &  =-\frac{T_{2}L_{1}+2T_{1}L_{2}+T_{0}L_{3}}{2M_{2}P_{1}%
}+\frac{P_{2}(T_{1}L_{1}+T_{0}L_{2})}{2M_{2}P_{1}^{2}}\nonumber\\
&  \quad+\frac{T_{0}L_{1}(3P_{1}P_{3}-5P_{2}^{2})}{24M_{2}P_{1}^{3}}.
\label{302}%
\end{align}
Note that there are up to the $3$rd order derivative terms in the expression.

To simplify the results, in the following we will introduce a recurrence
relation for $(T_{r},L_{r},P_{r})$ in $r$. Indeed, since there is only two
simple pole structure of $\mathcal{K}_{2}(z)$ in Eq.(\ref{pole}), one can
easily derive a recurrence relation valid for all energies. Let's first note
that for the $4$-point case,
\begin{equation}
\mathcal{K}(z)=\frac{k_{2}}{z-z_{2}}+\frac{k_{1}}{z}+\frac{k_{3}}{z-1}%
=\frac{k_{2}}{z-z_{2}}+\mathcal{K}_{2}(z).
\end{equation}
Projecting $\mathcal{K}_{2}(z)$ on the different polarizations and expanding
them at $z=z_{2}$\ gives%
\begin{equation}
\mathcal{K}_{2}^{X}(z)=\frac{e^{X}\cdot k_{1}}{z}+\frac{e^{X}\cdot k_{3}}%
{z-1}=\sum_{r\geq0}\frac{X_{r}}{r!}\left(  z-z_{2}\right)  ^{r}. \label{tls}%
\end{equation}
The first equation in Eq.(\ref{tls}) gives
\begin{equation}
T_{0}=\frac{e^{T}\cdot k_{3}}{z_{2}-1},\quad T_{1}=-\frac{e^{T}\cdot k_{3}%
}{\left(  z_{2}-1\right)  ^{2}}.
\end{equation}
Define
\begin{equation}
\sigma=\frac{1}{z_{2}}+\frac{1}{z_{2}-1}=\frac{T_{1}}{T_{1}-T_{0}}-\frac
{T_{1}}{T_{0}},\text{ }\delta=\frac{1}{z_{2}\left(  z_{2}-1\right)  }%
=\frac{T_{1}^{2}}{T_{0}(T_{0}-T_{1})}.
\end{equation}
For each function in Eq.(\ref{tls}), $z(z-1)\mathcal{K}_{2}^{X}$ has degree in
$z$ at most one. Comparing the coefficient of $\left(  z-z_{2}\right)  ^{r+2}$
gives, without any high-energy truncation, the recurrence relation%
\begin{equation}
X_{r+2}=-(r+2)\sigma X_{r+1}-(r+2)(r+1)\delta X_{r}\text{,\ }r\geq0,
\label{re}%
\end{equation}
which can be used to reduce the higher derivative terms to the lower ones
$(T_{0},T_{1},L_{0},L_{1},P_{1})$. Note that $P_{0}=0$ by Eq.(\ref{spt}). We
list some of the results here
\begin{align}
T_{2}  &  =-2\sigma T_{1}-2\delta T_{0},\nonumber\\
L_{2}  &  =-2\sigma L_{1}-2\delta L_{0},\nonumber\\
L_{3}  &  =6(\sigma^{2}-\delta)L_{1}+6\sigma\delta L_{0},\nonumber\\
P_{2}  &  =-2\sigma P_{1},\nonumber\\
P_{3}  &  =6(\sigma^{2}-\delta)P_{1}. \label{111}%
\end{align}
One can now use Eq.(\ref{111}) to simplify Eq.(\ref{302}) and obtain
\begin{equation}
Q_{302}=T_{0}L_{1}+\frac{1}{M_{2}P_{1}}\left[  2\sigma T_{1}+\frac{13}%
{12}(3\delta-\sigma^{2})T_{0}\right]  L_{1}+\delta(2T_{1}-\sigma T_{0}%
)L_{0}\equiv Q_{302}^{R}. \label{2}%
\end{equation}

The next step is to make use of $HDKI$ to further simplify Eq.(\ref{2}) and
express $Q_{302}$ in terms of $(T_{0},T_{1})$ only. We first note that with
momentum conservation and the $SPE$ in Eq.(\ref{spe}), Eq.(\ref{K22}) together
with the definition in Eq.(\ref{tls}) give the exact rational $K$-identity
\begin{equation}
\left(  \mathcal{K}_{2}\right)  ^{2}=\left(  \mathcal{K}_{2}^{T}\right)
^{2}+\left(  \mathcal{K}_{2}^{L}\right)  ^{2}-\left(  \mathcal{K}_{2}%
^{P}\right)  ^{2}+\frac{2\mathcal{K}_{2}^{L}}{M_{2}\left(  z-z_{2}\right)
}=\frac{2}{z^{2}}+\frac{2}{(z-1)^{2}}+\frac{2}{z(z-1)}. \label{abc}%
\end{equation}
The right-hand side of Eq.(\ref{abc}) is regular at $z=z_{2}$. Writing its
Taylor expansion around $z_{2}$ with $S_{r}$ as its coefficient , we get, at
each $r\geq0$,
\begin{equation}
\sum_{j=0}^{r}\frac{T_{j}T_{r-j}+L_{j}L_{r-j}-P_{j}P_{r-j}}{j!(r-j)!}%
+\frac{2M_{2}P_{r+1}}{(r+1)!}=S_{r} \label{abc2}%
\end{equation}
where
\begin{equation}
S_{r}=-\left[  \frac{1}{z_{2}^{r+1}}-\frac{1}{\left(  z_{2}-1\right)  ^{r+1}%
}\right]  +2\left(  -1\right)  ^{r}\left(  r+1\right)  \left[  \frac{1}%
{z_{2}^{r+2}}+\frac{1}{\left(  z_{2}-1\right)  ^{r+2}}\right]  . \label{SR}%
\end{equation}
The first three source coefficients reduce to
\begin{equation}
S_{0}=2\delta^{2}+6\delta,\quad S_{1}=-2\sigma\delta(2\delta+3),\quad
S_{2}=2\delta^{2}(3\delta^{2}+13\delta+9). \label{SS}%
\end{equation}
So in the $(T_{r},L_{r},P_{r})$ basis, the three $HDKI$ in Eq.(\ref{HD1}) to
Eq.(\ref{HD3}) can be written as
\begin{align}
D_{0}  &  =T_{0}^{2}+L_{0}^{2}+2M_{2}P_{1}=S_{0},\nonumber\\
D_{1}  &  =2T_{0}T_{1}+2L_{0}L_{1}+M_{2}P_{2}=S_{1},\nonumber\\
D_{2}  &  =T_{1}^{2}+T_{0}T_{2}+L_{1}^{2}+L_{0}L_{2}-P_{1}^{2}+\frac
{M_{2}P_{3}}{3}=S_{2}. \label{DDD}%
\end{align}
One can further use the recurrence relation in Eq.(\ref{111}) to remove
$P_{2}$, $T_{2}$ and $L_{2}$, and simplify Eq.(\ref{DDD}) to
\begin{align}
T_{0}^{2}+L_{0}^{2}+2M_{2}P_{1}  &  =2\delta^{2}+6\delta,\nonumber\\
L_{0}(L_{1}-\rho L_{0})  &  =\left(  1+\frac{2}{1-\rho}\right)  \delta
^{2}-M_{2}P_{1}\delta,\nonumber\\
(L_{1}-\rho L_{0})^{2}-P_{1}^{2}  &  =2\left(  \frac{\rho}{1-\rho}\right)
^{2}\delta^{2} \label{45}%
\end{align}
where%
\begin{equation}
\rho=\frac{T_{1}}{T_{0}}.
\end{equation}
Finally, one can use $HDKI$ in Eq.(\ref{45}) to express $L_{0}$, $L_{1}$ and
$P_{1}$ in terms of $(T_{0},T_{1})$ up to the order $\mathcal{O}(T_{0}^{-1})$,
and express $Q_{302}^{R}$ in Eq.(\ref{2}) in terms of $(T_{0},\rho)$
\begin{equation}
Q_{302}^{R}=-\frac{T_{0}^{3}}{4}-\frac{T_{0}\rho^{2}(\rho^{2}-\rho
+25)}{24(1-\rho)^{2}}\equiv Q_{302}^{S}%
\end{equation}
where $Q_{302}^{S}$ depends only on $(T_{0},T_{1})$ and is the final
simplified form of $Q_{302}$ in Eq.(\ref{302}). Alternatively, one can express
$Q_{302}^{S}$ in terms of energy $E$ and scattering angle $\theta$
\begin{align}
Q_{302}^{S}(E,\theta)  &  =\frac{E^{3}}{4}\sin^{3}\theta\,\cot^{6}%
\!\frac{\theta}{2}\nonumber\\[0.03in]
&  -\frac{E}{96}\sin\theta\,\cot^{6}\!\frac{\theta}{2}\left(  47\cos^{2}%
\theta-96\cos\theta+189\right)  +\mathcal{O}\left(  E^{-1}\right)  .
\end{align}

In sum, to simplify the expression in Eq.(\ref{302}), one needs to make use of
both the $3$ $HDKI$ in Eq.(\ref{DDD}) and the recurrence relations in
Eq.(\ref{111}). In other words, the amplitude $Q_{302}$ in Eq.(\ref{302}) can
be divided into three vanishing terms with $HDKI$ and a remainder term
$Q_{302}^{S}$ depending only on $(T_{0},T_{1})$ as following (up to the order
$\mathcal{O}(T_{0}^{-1})$)%

\begin{align}
Q_{302}  &  =\frac{T_{0}}{2M_{2}}(D_{0}-S_{0})\nonumber\\
&  +\frac{L_{0}-M_{2}(\delta+2\sigma)}{2T_{0}}(D_{1}-S_{1})\nonumber\\
&  -\frac{M_{2}}{T_{0}}(D_{2}-S_{2})\nonumber\\
&  +Q_{302}^{S}. \label{8}%
\end{align}

Similar calculation can be performed for the state in Eq.(\ref{st1}). The
expansion in Eq.(\ref{qq}) gives%

\begin{align}
Q_{300}  &  =Q_{300}^{(0)}+Q_{300}^{(1)}\nonumber\\
Q_{300}^{(0)}  &  =T_{0}^{3},\nonumber\\
Q_{300}^{(1)}  &  =-\frac{3T_{0}^{2}T_{2}+6T_{0}T_{1}^{2}}{2M_{2}P_{1}}%
+\frac{3P_{2}T_{0}^{2}T_{1}}{2M_{2}P_{1}^{2}}+\frac{T_{0}^{3}(3P_{1}%
P_{3}-5P_{2}^{2})}{24M_{2}P_{1}^{3}}.
\end{align}
Similarly the amplitude can be divided into $3$ vanishing terms with $HDKI$
and a remainder term (up to the order $\mathcal{O}(T_{0}^{-1})$)%
\begin{align}
Q_{300}  &  =\frac{T_{0}(3P_{1}P_{3}-5P_{2}^{2})}{24M_{2}P_{1}^{3}}%
(D_{0}-S_{0})\nonumber\\
&  +\frac{3(T_{0}P_{2}-T_{1}P_{1})}{4M_{2}P_{1}^{2}}(D_{1}-S_{1})-\frac
{3T_{0}}{2M_{2}P_{1}}(D_{2}-S_{2})+Q_{300}^{S}.
\end{align}
where the simplified form of the remainder term is%
\begin{equation}
Q_{300}^{S}=T_{0}^{3}+\frac{T_{0}\rho^{2}(37\rho^{2}-49\rho+13)}{6(1-\rho
)^{2}}.
\end{equation}

\section{The $Q_{320}$ Amplitude}

In the leading order $HSSA$ calculation with $m\neq0$ in Eq.(\ref{HES}),
$u^{(2m)}(x_{0})=0$ since $K_{0}^{L}=K_{0}^{P}=f_{0}^{\prime}=0$ in
Eq.(\ref{ff}) due to the $SPE$ in Eq.(\ref{spt}). There is a naive order
problem \cite{ChanLee,ChanLee2,Regge}, and one needs to calculate next to
leading order terms in Eq.(\ref{qq}). For example, for the state in
Eq.(\ref{st2}) with $m=1$, to obtain the leading order $HSSA$, one has to
calculate $Q_{320}^{(1)}$ as $Q_{320}^{(0)}=0$ in the leading order $HSSA$
calculation. For the next to leading order $HSSA$ calculation with $m=1$ as we
are considering in this section, we expect to encounter similar naive order
problem. So we calculate up to the $Q^{(2)}$ term in the expansion in
Eq.(\ref{qq}) and obtain%
\begin{align}
&  Q_{320}=Q_{320}^{(0)}+Q_{320}^{(1)}+Q_{320}^{(2)}\nonumber\\[0.04in]
={}  &  \frac{1}{8M_{2}^{2}P_{1}^{2}}\bigl[T_{4}L_{0}^{2}+8T_{3}L_{0}%
L_{1}+12T_{2}L_{1}^{2}+12T_{2}L_{0}L_{2}\nonumber\\
&  \hspace{49pt}+24T_{1}L_{1}L_{2}+8T_{1}L_{0}L_{3}+6T_{0}L_{2}^{2}%
+8T_{0}L_{1}L_{3}+2T_{0}L_{0}L_{4}\bigr]\nonumber\\[0.03in]
&  -\frac{5P_{2}}{12M_{2}^{2}P_{1}^{3}}\bigl[T_{3}L_{0}^{2}+6T_{2}L_{0}%
L_{1}+6T_{1}L_{1}^{2}+6T_{1}L_{0}L_{2}\nonumber\\
&  \hspace{66pt}+6T_{0}L_{1}L_{2}+2T_{0}L_{0}L_{3}\bigr]\label{qqq}\\[0.03in]
&  +\left[  -\frac{1}{2M_{2}P_{1}}+\frac{35P_{2}^{2}-15P_{1}P_{3}}{48M_{2}%
^{2}P_{1}^{4}}\right]  \bigl[T_{2}L_{0}^{2}+4T_{1}L_{0}L_{1}+2T_{0}L_{1}%
^{2}+2T_{0}L_{0}L_{2}\bigr]\nonumber\\[2pt]
&  +\left[  \frac{P_{2}}{2M_{2}P_{1}^{2}}+\frac{-6P_{1}^{2}P_{4}+35P_{1}%
P_{2}P_{3}-35P_{2}^{3}}{48M_{2}^{2}P_{1}^{5}}\right]  \bigl[T_{1}L_{0}%
^{2}+2T_{0}L_{0}L_{1}\bigr]\nonumber\\[2pt]
&  +T_{0}L_{0}^{2}\biggl[1+\frac{3P_{1}P_{3}-5P_{2}^{2}}{24M_{2}P_{1}^{3}%
}-\frac{P_{5}}{48M_{2}^{2}P_{1}^{3}}+\frac{7P_{2}P_{4}}{48M_{2}^{2}P_{1}^{4}%
}+\frac{35P_{3}^{2}}{384M_{2}^{2}P_{1}^{4}}\nonumber\\
&  \hspace{57pt}-\frac{35P_{2}^{2}P_{3}}{64M_{2}^{2}P_{1}^{5}}+\frac
{385P_{2}^{4}}{1152M_{2}^{2}P_{1}^{6}}\biggr].\nonumber
\end{align}
In the above calculation, unlike $Q_{320}^{(0)}=0$ in the leading $HSSA$
calculation, $Q_{320}^{(0)}\neq0$ in the next to leading $HSSA$ calculation.
However, $Q_{320}^{(0)}$ in Eq.(\ref{qqq}) is of subleading order in energy
comparing to $Q_{320}^{(1)}$ which is of leading order in energy.

Note that in addition to $T_{4}$, $L_{4}$ and $P_{4}$ terms, there exists an
higher derivative $P_{5}$ term. So we expect to use higher recurrence
relations similar to Eq.(\ref{111}) to simplify $Q_{320}$. Moreover, in
addition to Eq.(\ref{DDD}) and Eq.(\ref{SS}), we need to calculate both the
l.h.s of Eq.(\ref{abc2}) with $m=3,4$
\begin{align}
D_{3}={}  &  \frac{T_{0}T_{3}}{3}+T_{1}T_{2}+\frac{L_{0}L_{3}}{3}+L_{1}%
L_{2}-P_{1}P_{2}+\frac{M_{2}P_{4}}{12},\nonumber\\
D_{4}={}  &  \frac{T_{0}T_{4}+L_{0}L_{4}}{12}+\frac{T_{1}T_{3}+L_{1}%
L_{3}-P_{1}P_{3}}{3}+\frac{T_{2}^{2}+L_{2}^{2}-P_{2}^{2}}{4}+\frac{M_{2}P_{5}%
}{60}.
\end{align}
and Eq.(\ref{SR}) with $r=3,4$ {%
\begin{equation}
S_{3}=-2\sigma\delta^{2}(6+13\delta+4\delta^{2}),\qquad S_{4}=2\delta
^{3}(15+50\delta+31\delta^{2}+5\delta^{3}).
\end{equation}
Finally, }$Q_{320}$ can be divided into $5$ vanishing terms with $HDKI$ and a
remainder term as following%
\begin{align}
Q_{320}  &  =\Bigg[T_{0}\biggl(\frac{3P_{1}P_{3}-5P_{2}^{2}}{24M_{2}P_{1}^{3}%
}-\frac{P_{5}}{48M_{2}^{2}P_{1}^{3}}+\frac{7P_{2}P_{4}}{48M_{2}^{2}P_{1}^{4}%
}\nonumber\\
&  +\frac{35P_{3}^{2}}{384M_{2}^{2}P_{1}^{4}}-\frac{35P_{2}^{2}P_{3}}%
{64M_{2}^{2}P_{1}^{5}}+\frac{385P_{2}^{4}}{1152M_{2}^{2}P_{1}^{6}%
}\biggr)\nonumber\\
&  \qquad+T_{1}\left(  \frac{P_{2}}{2M_{2}P_{1}^{2}}+\frac{-6P_{1}^{2}%
P_{4}+35P_{1}P_{2}P_{3}-35P_{2}^{3}}{48M_{2}^{2}P_{1}^{5}}\right) \nonumber\\
&  \qquad+T_{2}\left(  -\frac{1}{2M_{2}P_{1}}+\frac{35P_{2}^{2}-15P_{1}P_{3}%
}{48M_{2}^{2}P_{1}^{4}}\right)  -\frac{5T_{3}P_{2}}{12M_{2}^{2}P_{1}^{3}%
}+\frac{T_{4}}{8M_{2}^{2}P_{1}^{2}}\Bigg](D_{0}-S_{0})\label{533}\\[0.08in]
&  +\Bigg[T_{0}\left(  \frac{P_{2}}{2M_{2}P_{1}^{2}}+\frac{-6P_{1}^{2}%
P_{4}+35P_{1}P_{2}P_{3}-35P_{2}^{3}}{48M_{2}^{2}P_{1}^{5}}\right) \nonumber\\
&  \qquad+T_{1}\left(  -\frac{1}{M_{2}P_{1}}+\frac{35P_{2}^{2}-15P_{1}P_{3}%
}{24M_{2}^{2}P_{1}^{4}}\right)  -\frac{5T_{2}P_{2}}{4M_{2}^{2}P_{1}^{3}}%
+\frac{T_{3}}{2M_{2}^{2}P_{1}^{2}}\Bigg](D_{1}-S_{1})\nonumber\\[6pt]
&  +\Bigg[-\frac{T_{0}}{M_{2}P_{1}}+\frac{T_{0}(35P_{2}^{2}-15P_{1}P_{3}%
)}{24M_{2}^{2}P_{1}^{4}}-\frac{5T_{1}P_{2}}{2M_{2}^{2}P_{1}^{3}}+\frac{3T_{2}%
}{2M_{2}^{2}P_{1}^{2}}\Bigg](D_{2}-S_{2})\nonumber\\[6pt]
&  +\frac{1}{M_{2}^{2}P_{1}^{2}}\left(  3T_{1}-\frac{5T_{0}P_{2}}{2P_{1}%
}\right)  (D_{3}-S_{3})+\frac{3T_{0}}{M_{2}^{2}P_{1}^{2}}(D_{4}-S_{4}%
)+Q_{320}^{S}.\nonumber
\end{align}
{ }where the greatly simplified form of the remainder term $Q_{320}^{S}$ above
from $Q_{320}$ in Eq.(\ref{qqq}) is%
\begin{equation}
Q_{320}^{S}=\frac{T_{0}^{3}}{8}+\frac{T_{0}\rho^{2}(73\rho^{2}+95\rho
+49)}{48(1-\rho)^{2}}.
\end{equation}
We note that the first terms of $Q_{302}^{S}$, $Q_{300}^{S}$ and $Q_{320}^{S}$
are all proportional to each others as expected from ratios in the leading
order $HSSA$. \cite{ChanLee,ChanLee2,CHLTY2,CHLTY1}

\section{Conclusion}

In conclusion, it is crucial to note that : (A) the expansions we proposed in
Eq.(\ref{tt}) and Eq.(\ref{qq}) contain only finite number of terms for each
order in $M$, and (B) the recurrence relation in Eq.(\ref{re}) and the $HDKI$
in Eq.(\ref{HDm}) we used to simplify the calculation of higher order $HSSA$
are valid for all energies. So the calculation we have done in this letter can
be extended to arbitrary higher order corrections of $HSSA$ or stringy scaling
violations. This is in analogy to the calculation of $QCD$ corrections of
Bjorken scaling or Bjorken scaling violations through $GLAP$ equation
\cite{GL,AP} or current algebra.

\setcounter{equation}{0}

\begin{acknowledgments}
Sheng-Hong Lai is supported by the National Science and Technology Council
(NSTC), Taiwan, under Grant No. NSTC 114-2112-M-033 -014 -MY3. Jen-Chi Lee is
supported by a Grant from NYCU. Yi Yang is supported by the start-up funding
2025F0201-000-02 and the CFP funding 2026A0201-405-09 by ShanghaiTech University.
\end{acknowledgments}


\end{document}